\documentclass[
	a4paper, 
	10pt, 
	unnumberedsections, 
	twoside, 
]{LTJournalArticle}

\runninghead{} 

\footertext{\textit{RISC-V Summit Europe, Bologna, 8-12th June 2026}} 

\title{Revisiting Transputers with RISC-V} 

\author{%
	Rich Neale\textsuperscript{1} and Nick Brown\textsuperscript{1}
}

\date{\footnotesize\textsuperscript{\textbf{1}}EPCC, The University of Edinburgh}

\renewcommand{\maketitlehookd}{%
	\begin{abstract}
		\noindent The transputer is a famous High Performance Computing (HPC) architecture from the late 1980s/early 1990s, with Inmos being arguably the most famous example. Embodying a communication-centric, distributed-memory MIMD architecture designed explicitly for scalable parallel process networks, there are numerous potential efficiency advantages to this approach. In a world where scientific programmers are ever demanding more performance, but having to balance this with energy efficiency, this approach is worth another look. The Esperanto ET-SoC-1 was a 1,088-core RISC-V manycore accelerator organised around a mesh network-on-chip (NoC) with hierarchical cache and scratchpad memory structures. Purchased and released by the AI foundry who are focussed on open source, they are emphasising the transputer credentials of the architecture. In this abstract and associated poster we provide an independent exploration around how parallel code written for a T800 transputer array may be systematically mirrored onto the ET-SoC-1 compute fabric. We identify architectural similarities and highlight key divergences.
	\end{abstract}
}

\begin{document}

\maketitle 


\section{Introduction}

The INMOS transputer family \autocite{Homewood1987}, introduced in the mid-1980s, represented a radical departure from conventional microprocessor design. Rather than optimising single-thread performance, each transputer integrated a processor, local SRAM (4 KiB on the T800), and four serial communication links on a single chip. The programming model was rooted in Hoare's Communicating Sequential Processes (CSP) \autocite{Hoare1978}, realised through the occam programming language, designed by David May. Occam expressed concurrency through synchronous, typed channels and parallel composition, yielding systems amenable to formal verification.

Indeed, the Meiko Computing Surface housed approximately 400 T800 transputers \autocite{Wallace1990} and demonstrated transputer-based message passing across disciplines from lattice QCD to neural network simulation. Despite these successes, the transputer could not keep pace with RISC processors, such as the DEC Alpha and Sun UltraSPARC, in single-thread performance, and investment shifted away from transputers.

In recent years Esperanto developed and released their ET architecture built around their ET-Minion and ET-Maxion cores. A minion is a simple, in-order, RISC-V core that feeds an attached vector/tensor unit and a maxion is a more powerful out of order RISC-V core that can run Linux. Thirty two minion cores are grouped into a \emph{shire} and share 4MB of SRAM configurable as cache or scratchpad. The ET-SoC-1 comprised thirty four shires, giving a total of 1088 minion cores, along with four maxions. 

Whilst Esperanto unfortunately ceased trading in summer 2025, their ecosystem was purchased by the AI foundry who are committed to open source. Indeed, they have already released on Github the full software ecosystem including an architectural simulator.

Shires are interconnected by a 2D mesh NoC and this structure, a regular grid of processing-plus-memory tiles on a packet-switched network, has a striking resemblance to a transputer array of the Inmos T800. Indeed, the AI Foundry say that the \emph{T} in \emph{ET} stands for \emph{Transputer} and it is this claim we explore here. 

\section{Architectural comparison}
In this section we explore a comparison between the T800 transputer architecture and that of the ET-SoC-1 across ten dimensions as summarised in Table \ref{tab:arch-comparison}. Each subsection explores a crucial aspect of this, each comprising several dimensions from Table \ref{tab:arch-comparison}.

\subsection{Shires vs Transputer Nodes}
The most obvious comparison would be one ET-SoC-1 Minion shire to one transputer node. The T800 provided one core with 4 KiB SRAM and four 20 Mbit/s links, an ET shire provides 32 cores, 4 MiB SRAM, and a NoC interconnect with 256 Gbit/s bandwidth. Within each shire, the 32 cores share memory and this enables conventional shared-memory parallelism for inner loops. Between shires, all data exchange must be undertaken by explicit channel operations, imposing message-passing semantics at the inter-shire level. By comparison, the T800 transputer was entirely message passing based via channels, there was no concept of shared memory.

\subsection{Scratchpad vs Node RAM}
The ET-SoC-1’s SRAM is software-configurable per bank as an L2 cache or scratchpad memory. Configuring all banks as scratchpad mirrors the transputer’s explicit cacheless memory model, albeit with a shire containing three orders of magnitude more (4 MiB vs 4KiB) memory. It would be possible to partition a shire’s scratchpad memory could be partitioned into a working region for local computation and a message buffer. Whilst this abstraction is not provided natively by the ET-SoC API, it would be analogous to the transputer’s workspace/link-buffer distinction but at a much greater scale and useful to receiving messages such as halos during communication.

\subsection{Data Communication}

The concept of a communications \emph{channel} was central in the transputer and this provided synchronous, blocking, point-to-point message passing communications. Whilst such a construct does not exist directly on the ET-SoC-1, it could be implemented as a structure in the receiver’s scratchpad by a data slot, a ready flag, and a consumed flag and then synchronised via RISC-V AMO instructions; the sender writes data to the receiver's scratchpad via the NoC, then atomically sets a ready flag. The receiver polls on ready, copies the data, and atomically sets a consumed flag. The sender waits on consumed before reusing the slot.

This approach would preserve the rendezvous semantics whilst exploiting the unified address space. Unlike the T800’s four hardware links, the number of channels per shire is limited only by scratchpad capacity. Double-buffering overlaps communication with computation, as occam’s PAR did on the original hardware.

\section{Performance comparison}

The T800 ran at 20 MHz and achieved approximately 1–1.5 Mflops on single-precision BLAS kernels~\autocite{Wallace1990}. At chip level the ET-SoC-1 delivers 12.5 TFLOPs FP32~\autocite{Brown2025CUG}, or approximately 11.5 GFLOPs per ET-Minion core, representing roughly four orders of magnitude improvement in single-precision throughput per core. A 32-core ET shire would exceed the T800 by over five orders of magnitude in raw single-precision throughput.

\section{Conclusion}
The ET-SoC-1's combination of configurable scratchpad memory, mesh NoC, on-die Linux cores, and open RISC-V ISA makes it particularly well suited to revisiting the transputer paradigm and associated Communicating Sequential Processes (CSP) style parallelism. Table~\ref{tab:arch-comparison} summarises the key architectural similarities and differences discussed in this paper. Whilst existing RISC-V HPC platforms such as the SG2042 have demonstrated competitive compute performance, they remain limited by off-chip memory bandwidth~\autocite{Brown2023}. The ET-SoC-1's on-chip memory locality offers a fundamentally different design approach, similar to the transputer but massively scaled up due to technology improvements in the past 30 years, that have the potential to address this bottleneck especially for memory intensive HPC workloads. The transputer's failure was perhaps more commercial than technical. With the rise of RISC-V's open ISA, and the recent open-sourcing of the ET-SoC-1 architecture under Ainekko's AI Foundry initiative \autocite{Ainekko2025}, the time may be right to revisit architectures that depart significantly from the classical von Neumann model. 

\begin{table}[h]
\centering
\caption{Architectural comparison of the Inmos T800 and AI Foundry ET-SoC-1.}
\label{tab:arch-comparison}
\small
\begin{tabular}{l l l}
\toprule
Dimension & T800 & ET-SoC-1 \\
\midrule
Scaling          & Chip-to-chip & On-die \\
Concurrency     & Hardware-native MIMD & Emergent manycore \\
Comms  & Comms-centric & Compute-centric \\
Processor  & Custom ISA & Open ISA \\
Memory     & Off-chip (von Neumann) & On-chip locality \\
Latency  & Latency-optimised & Throughput-optimised \\
Messaging     & Hardware primitive & Software-mediated \\
ILP                   & Process-concurrent & Task-parallel \\
Determinism           & Determinism-first & Utilisation-first \\
Composition    & Topology-flexible & Topology-fixed \\
\bottomrule
\end{tabular}
\end{table}


\printbibliography 


\end{document}